\documentclass[authoryear,a4paper,12pt]{elsarticle}
\usepackage[figuresright]{rotating}
\usepackage{url}
\usepackage{amsmath,amssymb}
\usepackage{color}
\usepackage{graphics}
\usepackage[ruled,vlined]{algorithm2e}
\usepackage{hyperref}
\usepackage{xcolor}
\usepackage{float}
\usepackage{lineno}
\usepackage{caption}
\usepackage{subcaption}
\usepackage{graphicx}
\usepackage{comment}
\usepackage{comment}
\usepackage{multirow}
\usepackage{booktabs}
\usepackage{graphicx}
\usepackage{setspace} 
\newtheorem{Theorem}{Theorem}[section]
\newtheorem{Remark}{Remark}[section]

\newtheorem{Lemma}{Lemma}[section]
\newtheorem{Definition}{Definition}[section]
\newcommand\mybox{\hbox to 0pt{}\hfill$\rlap{$\sqcap$}\sqcup$}
\newcommand{\unitv}{\vec{\mathbf{1}}} 

\journal{International Review of Financial Analysis}

\begin{document}
	
			
	\begin{frontmatter}
	
		
			\author{Przemys{\l}aw Juszczuk}
			
			\affiliation{organization={University of Economics},
					addressline={1 Maja 50}, 
					city={Katowice},
					postcode={40-287}, 
					country={Poland}
			}
		
		\author{Ignacy Kaliszewski}
		
		\affiliation{organization={Systems Research Institute,  Polish Academy of Sciences},
			addressline={Newelska~6}, 
			city={Warsaw},
			postcode={01-447}, 
			country={Poland}
		}
		
			\author{Janusz Miroforidis\corref{cor1}}
		
			\affiliation{organization={Systems Research Institute, Polish Academy of Sciences},
			addressline={Newelska~6}, 
			city={Warsaw},
			postcode={01-447}, 
			country={Poland}
		}
				\cortext[cor1]{Corresponding author}
				\ead{janusz.miroforidis@ibspan.waw.pl}

		\title{Environmental, Social, and Governance-aware portfolio investing in the presence of the risk-free asset and cardinality constraint}
	
\begin{abstract}	
	In the financial research community, the need to consider more aspects than return and risk, such as dividends, liquidity, and social responsibility, was noticed early. In particular, the popularity of environmental, social, and governance responsible investment has considerably increased over the past several decades. To measure how much such a responsibility is accounted for in portfolio investments, combinations of environmental, social, and governance factors in the aggregated form of composite indices are assigned to assets. Therefore, incorporating such indices into the 
	Markowitz problem, resulting in tri-objective optimization problems, is natural, and such extensions are present in the literature. 
	However, all of them consider only continuous variables, which results in smooth efficient frontiers. When the portfolio cardinality constraint and constraints on the lower and upper limits for asset fractions in the portfolio are considered, as we do, which necessitate the use of discrete variables, some of the findings reported become irrelevant. We provide an analysis for the case with both types of constraints and propose an adequate investment scheme. \textcolor{black}{The scheme covers the option to include shares of the risk-free asset in portfolios.} We illustrate the operation of this scheme with realistic data.
\end{abstract}


\end{frontmatter}



\section{Introduction}
Despite its limitations, the portfolio investing problem, first formulated as an optimization problem by Harry Markowitz \citep{Markowitz1952}, is a springboard for more practical problem framings. It is a bi-objective optimization problem with the mean (expected) return (MR)  from the invested portfolio and the variance of the mean return (VAR) as the criteria, under the condition that all available capital has to be spent. Additional conditions on portfolio cardinality, originally not considered by Markowitz, and on lower and upper limits on instrument shares in portfolios bring the MR--VAR portfolio investment problem (MR--VAR problem)  closer to the practice of portfolio investments. Variance is meant to represent portfolio risk. However, the standard deviation of the mean return (STDEV) is a more appropriate measure of portfolio risk than variance. Variance does not satisfy the postulate for a risk measure to be positively homogeneous \citep{Artzner1999}, while the standard deviation does. Therefore, below we opt for and deal with STDEV rather than with VAR, and we address the MR--STDEV portfolio investing problem (MR--STDEV problem).

Formally, the solution to the portfolio investing problem consists of a set of efficient portfolios ({\it the efficient set}, see Section 3 for the formal definition). In practice, where the investor is interested in one portfolio, his/her {\it most preferred portfolio}, the solution is a portfolio selected by him/her from the efficient set. What is the most preferred portfolio is the investor's subjective opinion. A common way to select the most preferred portfolio is to impose a limit on the value of MR and minimize STDEV under the condition that the mean return is not smaller than the limit. Alternatively, one can set a limit on the STDEV and maximize MR under the condition that the STDEV is not larger than the limit.

The MR--STDEV problem assumes that all assets that can be selected for portfolios are risky and that short selling is not allowed. This assumption is rather restrictive since it excludes investors who invest a part of the capital in risk-free assets, i.e., assets issued by highly credible institutions like country governments. A risk-free asset yields a fixed income, and its STDEV is zero. On a given market, there can be only one risk-free asset.

\begin{figure}[ht]
\centering
\includegraphics[scale=0.7]{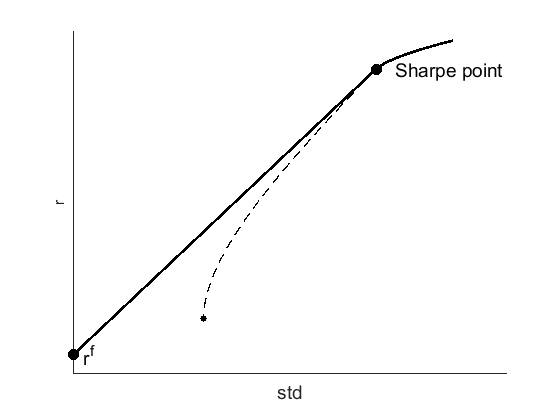}
\caption{The efficient frontier of the MR--STDEV problem (for consistency, here $r$  stands for MR, $std$ stands for STDEV, cf. the notation introduced in Section \ref{esg}) with the risk-free asset – the solid line. The dashed line shows the part of the efficient frontier of the canonical MR--STDEV problem with MR lower than the MR of the Sharpe portfolio.}
\label{Figure1}
\end{figure}

It is well known that with the risk-free asset and no short selling, the image of the set of efficient portfolios in the MR--STDEV space ({\it the efficient frontier}) is composed of two parts. One part is a fragment of the efficient frontier of the MR--STDEV problem without the risk-free asset, extending from the point of the maximal return to the point representing the Sharpe portfolio. The other part is the line segment extending from the point ($0, r^f$), where $r^f$ is the risk-free asset return, to the point representing the Sharpe portfolio (Sharpe point, cf. Figure \ref{Figure1}).\,\footnote{\mbox{ } In all illustrations in the text we use the original data for the three-assets problem considered by Markowitz in \citet{Markowitz1952} and augmented appropriately, see Appendix \ref{appendix_A}.} The Sharpe portfolio is a portfolio that maximizes the value of $(MR - r^f)/STDEV$.

In the financial research community, the need to consider more aspects than just return and risk, such as dividends, liquidity, social responsibility, and growth in sales, has been noticed early \citep{Jacob1984book, Elton2000, Elton2014book, Tobin1958}, however, without considering them directly in the framing of the MR--STDEV problem and its extensions (like, e.g., the cardinality constrained MR--STDEV problem \citep{Chang2000}). The recent interest in considering the MR--STDEV problem as a tri-objective problem, instead of a bi-objective one, can be attributed to Steuer. In a stream of papers with collaborators \citep{SteuerQiHirschberger2007, Steuer2008, Utz2014, Utz2015, Steuer2016portfolio}, he showed how additional linear constraints, notably the constraint enforcing a tilt towards socially responsible portfolios, offer a new perspective on portfolio investing. Recently, a term {\it eco-friendly portfolio} has been coined that refers to a collection of investment assets that prioritize environmental, social, and governance (ESG) factors \citep{Eco-fiendly2024}. However, none of those papers\textcolor{black}{, with the exception of \cite{Pedersen_2021},} allude to portfolio investments with the risk-free asset. Below, we fill this intriguing gap, \textcolor{black}{but in a more realistic setting, i.e., with the presence of the portfolio cardinality constraint, which requires using discrete variables and renders irrelevant some elegant constructs based on the asset continuity assumption, cf., e.g., \cite{SteuerQiWimmer2024}.
}

The main contribution of this study is as follows. First, we show how to include the risk-free asset in selecting the most preferred portfolio when observing three factors: MR, STDEV, ESG, and the portfolio cardinality constraint.
To do this, we: 1) extend the definition of the Sharpe portfolio, adapting it to tri-objective problems, 2) propose a two-stage investing procedure where the investor's preferences are expressed by targeted values of MR and an ESG index. We demonstrate the operation of this procedure on realistic MR and STDEV data with randomly generated ESG index values.

In addition to the Introduction, this paper consists of seven sections and three appendices. Section \ref{related_work} recalls what investing with the MR--STDEV problem with the risk-free asset is all about.  We also discuss previous works reporting on extending the MR--STDEV (MR--VAR) problem to include ESG factors. In Section \ref{esg}, a portfolio investing procedure for the tri-objective MR--STDEV--ESG problem in the presence of the risk-free asset is presented. In Section \ref{sharpe_s_der}, we show how to compute the Sharpe portfolio equivalent for the MR--STDEV--ESG problem. 
Section \ref{experiments} reports the results of numerical experiments. In Section \ref{limitations}, we list strengths and limitations of our approach. Section \ref{conclusions} contains conclusions and potential research directions.

\section{Related works}
\label{related_work}

\subsection{The MR--STDEV problem with the risk-free asset}
\label{risk-free}
Portfolio investing, in which the invested capital is split into risky assets and the risk-free asset, is a cornerstone of portfolio investments \citep{Jacob1984book, Elton2000,Elton2014book,Tobin1958}. 
Today, due to the globalization and computerization of financial markets, it is easier than ever for investors to access various types of financial instruments. 
Nothing prevents investors from investing, next to risky assets, in assets considered risk-free (such as treasury/corporate bonds, preferred stocks, or certificates of deposit), to which we refer below as the risk-free asset. 
However, in the context of the MR--STDEV problem, they all have zero standard deviation and therefore can be collectively referred to as {\it the risk-free asset}. 

As said, with the risk-free asset and in the absence of short selling, the efficient frontier of the MR--STDEV problem is composed of two segments (Figure \ref{Figure1}). The line segment is the Capital Market Line (CML) for the case with no short selling.  It is worth observing that investing in CML always involves as many assets as there are in the Sharpe portfolio plus one. This is because each portfolio represented on CML is a linear combination of the Sharpe portfolio and the risk-free asset. Another feature of CML is that it offers efficient portfolios in the range of returns between the return of the risk-free asset and the return of the all-risky assets portfolio with minimal standard deviation (cf. Figure \ref{Figure1}). Such portfolios are not available when only risky assets are considered. Numerical experiments with large real data instances (up to 600 assets) for the MR--VAR problem with the risk-free asset are reported in \cite{Juszczuk_all2023}.

Note that it is impossible to compute the efficient set of the MR--STDEV problem with the risk-free asset \textit{directly}. This is because the Sharpe portfolio has to be determined for that purpose first, and that requires solving a fractional programming problem. However, this can be done by transforming the fractional programming problem into a convex quadratic one, cf., e.g., \cite{Cornuejols2006,Cornuejols2018}.

\subsection{Portfolio investments with ESG}
\label{suitable-work}
A historical look at the ESG aspect is included in the paper \cite{Kirchhoff2024}, which examines the development of the concept.
An important work on environmental, social, and governance responsible investing is the report 'Who Cares Win' \citep{WhoCaresWin_2004}. The report provides recommendations for the financial industry to better integrate ESG factors in analysis and asset management. It also encourages academic institutions and research think tanks to conduct quantitative and qualitative research on ESG risks and opportunities. Steuer and his collaborators followed this suggestion in the works mentioned in the previous section.

The typology of ESG indicators is shown in \cite{Oliver_Yebenes2024}, where an analysis of these indicators and their potential impacts in the framework of nonfinancial information is conducted as well. It also examines how ESG indicators affect investment strategies, corporate reporting, and regulatory compliance -- particularly in light of the \cite{CSRD2022} of the European Union on corporate sustainability reporting.

Companies required to report ESG publish their data in reports that comply with regulations such as \cite{CSRD2022}. Rating agencies such as MSCI, 
S\,\&\,P\,Global, Moody's, Sustainalytics, rate companies on their ESG indices and make this data available to investors.

Many works on the portfolio selection problem, which are based on the MR--STDEV (or MR--VAR) problem and include ESG factors as an additional criterion, are present in the literature. Below, we refer only to a few of the most relevant to our portfolio selection method.

In \cite{Cesarone_2022}, the tri-objective MR--VAR--ESG problem is formulated, and the $\epsilon$-constraint method is applied to derive efficient portfolios with the help of an exact solver. The authors conduct an extensive empirical analysis on five real-world datasets to examine the performance of the 16 MR--VAR--ESG efficient portfolios. The MR--VAR--ESG problem with additional constraints is investigated in \cite{Garcia-Bernabeu_2024}. In this work, a multi-objective genetic algorithm is applied to provide an approximation of the efficient set of the problem, and the SMAA-TOPSIS method is selected as a decision-making support for picking the most preferred portfolio. In \cite{Mounir_2025}, a new method of measuring MR--VAR--ESG trade-offs in the MR--VAR--ESG problem with short-selling is shown. The method is based on the concept of curvature in differential geometry. The author claims that this new characterization of efficient portfolios could help investors select their most preferred portfolio. In \cite{Pedersen_2021}, it is proposed that the solution to the MR--VAR--ESG problem is found on the ESG-efficient frontier, i.e., on the set of points showing the highest attainable Sharpe ratio for each ESG level. 

However, in none of those papers are formulations with binary variables, necessary to model the portfolio cardinality constraint or constraints on the lower and upper limits for asset fractions in the portfolio, considered. As we shall see below, this has important analytical and computational consequences.

\section{Portfolio investing with an ESG index}
\label{esg}
\textcolor{black}{It is a common practice that the environmental, social, and governance factors of an (all-risky) asset are integrated to form a {\it composite ESG index} (cf., e.g., \cite{SPGlobal2025}).} 

As a rule, portfolio ESG scores are measured in the same manner as the portfolio mean return, namely by linear functions of portfolio compositions. MR--STDEV--ESG portfolio selection problem has the following form. Given portfolio $x$, let  $r(x) := \mu^\top x$ (MR), $std(x) := \sqrt{x^\top Q x}$ (STDEV),  
$esg(x) := \nu^\top x $  (ESG).

\begin{equation}
\label{3D_discr}
\begin{array}{c}
	\min \, std(x)    \\ 
	\max \, r(x)  \\
	\max esg(x) \\ \\
	\mbox{s.t. $x \in \bar{X}_0 :=$ } \left\{ x \ \left| \
	\begin{array}{l}
		x \in X_0 = \left\{ \begin{array}{c}
			\vec{1}x = 1 \\
			x_i \geq 0, \ i = 1,\dots,n
		\end{array}
		\right\}            \\ \\
		l_i  y_i \leq x_i \leq u_i y_i, \  y_i \in \{ 0, 1 \}, \ i = 1,\dots,n \\ \\
		z = \unitv y \leq k \\ \\
	\end{array}
	\right. \right\},
\end{array}
\end{equation}
where $x\in\mathbb{R}^n$ denotes portfolios, i.e., vectors of fractions of the unit of investment capital spent on individual $n$ assets, $Q$ is a covariance matrix, $\mu$ is a vector of asset mean returns, $\nu$ is a vector of ESG index values, $y = (y_1,\dots,y_n)$, $k$ is the cap for the number of assets in the portfolio, and $\unitv$ is the all-ones row vector. In this study, it is assumed that $Q$ is positive definite. For the rationale behind this, see, e.g., \cite{Cornuejols2006}, p. 139.
The nonnegativity constraint $x \geq 0$ excludes asset short selling. $Q$ and $\mu$ are estimated using statistical methods over time series of historical asset prices. Asset ESG index values are taken from publicly available repositories of financial data. 

\begin{figure}[ht]
\centering
\includegraphics[scale=0.7]{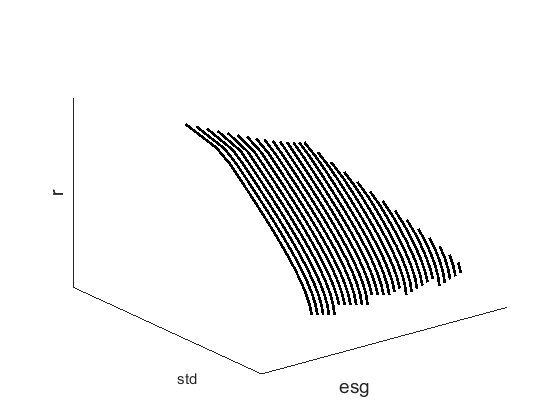}
\caption{The efficient frontier of the MR--STDEV--ESG problem; here $\bar{X}_0 = X_0$. \textcolor{black}{Each solid line represents a part of the whole efficient frontier for some fixed value of ESG; they extend from the maximum to minimum of MR attainable for that ESG level. The ragged shape of the efficient frontier is due to the polyhedral form of $X_0$.}}
\label{Figure2_A}
\end{figure}

MR--STDEV--ESG is a tri-objective optimization problem, and the dominance relation between portfolios is defined as follows. In this particular case, we say that
portfolio $x$ dominates portfolio $x'$ (and correspondingly, portfolio $x'$ is dominated by portfolio $x$) if $std(x) \leq std(x')$, $r(x) \geq r(x')$, $esg(x) \geq esg(x')$, and at least one of these three inequalities is strict. Portfolio $x \in \bar{X}_0$ that is not dominated by any other portfolio from $\bar{X}_0$ is \textit{efficient}.\,\footnote{\mbox{ }Likewise, we say that portfolio $x$ strictly dominates portfolio $x'$ (and correspondingly, portfolio $x'$ is strictly dominated by portfolio $x$) if $std(x) < std(x')$, $r(x) > r(x')$, $esg(x) < esg(x')$. Portfolio $x \in \bar{X}_0$ that is not strictly dominated by any other portfolio from $\bar{X}_0$ is \textit{weakly efficient}.} A set of all efficient portfolios forms the \textit{efficient set} ($N$). The set of all triples $(std(x), r(x), esg(x))$, $x \in N$, forms the \emph{efficient frontier} ($E$) (cf. Figure \ref{Figure2_A}).

A portfolio $x$ of the minimal standard deviation (and thus of minimal variance) that satisfies the targeted level $\bar{r}$ of MR and the targeted level $\overline{esg}$ of ESG can be found by solving the following optimization problem
\begin{equation}
\label{3D_discr_scalar}
\begin{array}{c}
	\min \, (std(x))^2    \\ \\
	\begin{array}{ll}
		\mbox{s.t. }  & r(x) \geq \bar{r}  \\ \\
		& 	esg(x) \geq \overline{esg} \\ \\
		& 	x \in \bar{X}_0 \, .
	\end{array}	
\end{array}
\end{equation}

The efficiency of portfolios that are solutions to problem (\ref{3D_discr_scalar}) is guaranteed if the objective function of (\ref{3D_discr_scalar}) is amended by the regularization term $-\rho(r(x) + esg(x))$ (the objective function becomes then a strictly decreasing function in $std, r,$ and $esg$, c.f. \cite{Miettinen_1999}), where $\rho$ is a sufficiently small positive number.\,\footnote{\mbox{ } Function $f(y)$ is strictly decreasing if $y \leq  y'$ componentwise and $y \neq y'$ implies $f(y) < f(y')$.} 

\subsection{Portfolio investing with an ESG index in the presence of the risk-free asset}
\label{suitable-free}

\textcolor{black}{The risk-free asset can be seen as an indicator of an economic system, such as a country, considered as a whole.} In contrast, risky instruments have their individual characteristics that, as a rule, do not need to correlate whatsoever with the risk-free asset. It is quite understandable that ESG indices for these two classes are calculated by different methodologies and are incomparable (cf., e.g., \cite{RWI2023, ESG2024}). Thus, they cannot form together with risky assets a linear aggregate criterion. However, below we show how this obstacle can be circumvented. For the moment, we assume only the risk-free asset has assigned values ${std}^{f}=0$, $r^f > 0$, $esg^f > 0$.

To deal with an ESG index and the risk-free asset, we need to extend the classic definition of the Sharpe portfolio, of the Sharpe portfolio, $\bar{x}^{Sharpe} = \max_{x \in \bar{X}_0} \frac{(r(x) - r^f)}{std(x)}$. 

\begin{Definition}
\label{Sharpe_def}
Let ${esg}^{\text{max}} = \max_{x \in \bar{X_0}} esg(x)$.
For a given ESG index value $\overline{esg}, \ \overline{esg} \leq esg^{\text{max}}$, the Sharpe$(\overline{esg})$ portfolio, denoted $x^{Sharpe(\overline{esg})}$, is the efficient portfolio that satisfies $esg(x) \geq  \overline{esg}$ and has the highest value of $(r(x) - r^f)/std(x)$.
\end{Definition}

\begin{figure}[ht]
\centering
\includegraphics[scale=0.7]{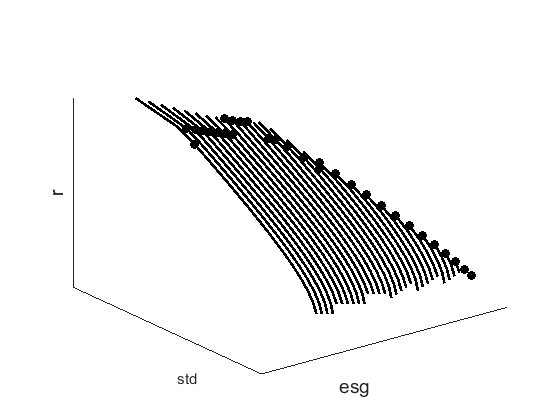}
\caption{The efficient frontier of the MR--STDEV--ESG problem;
	Sharpe$({\overline{esg})}$ points
	are represented by bullets; here $\bar{X}_0 = X_0$.}
\label{Figure2_0}
\end{figure}

In the absence of the ESG index, this definition reduces to the classic definition of the Sharpe portfolio. Note that, due to the presence of binary variables, the uniqueness of the Sharpe portfolio, whether with or without the ESG dimension, is no longer guaranteed. We tackle this problem in Section \ref{sharpe_s_der}.

In the presence of the risk-free asset, in the same manner as in the MR–STDEV case, one can attempt to compute portfolios that for given MR and ESG offer smaller STDEV than when considering only risky assets. However, as shown below, this can be possible only for a subset of $esg^f$ admissible values. 

\color{black}{We present now an algorithmic scheme that enables the investor to find an investing portfolio that satisfies his/her preference to MR and STDEV for a targeted level of ESG. The rationale for the scheme is as follows.

First, the investor selects the preferred but realistic value of ESG, i.e., a value that is less or equal the maximum that can be achieved in the problem.

Second, for the selected value of ESG, the Sharpe portfolio, as specified by Definition \ref{Sharpe_def}, is calculated. 

Third, it is identified whether the selected value of MR is equal to or less than the return corresponding to the Sharpe portfolio. If yes, a portfolio being a combination of the Sharpe portfolio and the risk-free asset if found. Otherwise, an efficient portfolio, not worse in ESG than the selected value and not worse in MR than the selected value, is found.

\color{black}

\vspace{0.3cm}
\noindent
\underline{Investing with the ESG index and the risk-free asset:} \linebreak \underline{the TRIPLE AIMS scheme}.

\noindent
\textbf{BEGIN}

\noindent
1. Compute $esg^{\text{max}} = \max_{x \in \bar{X}_0} esg(x)$.

\noindent
2. Select $\overline{esg} \le esg^{\text{max}}$, the targeted level of the portfolio ESG index.

\noindent
3. Find portfolio $x^{Sharpe(\overline{esg})}$ with 

$(std(x^{Sharpe(\overline{esg})}),r(x^{Sharpe(\overline{esg})}),esg(x^{Sharpe(\overline{esg})}))$ \textcolor{black}{(as detailed in Section~\ref{sharpe_s_der}}).

\noindent
4.  Compute $r^{\text{max}}({\overline{esg}}) = \max_{x \in X_0, \ esg(x) \geq \overline{esg}} \ r(x)$.

\noindent
5. Select $\bar{r}$, \ $r^f \le \bar{r} \le r^{\text{max}}({\overline{esg}})$, the targeted level of the portfolio mean return.

\noindent
6. Check whether $\bar{r} \leq r(x^{Sharpe(\overline{esg})})$.

\vspace{0.3cm}
{\bf Case A}. $\bar{r} \leq r(x^{Sharpe(\overline{esg})})$.

Build portfolio $x(\bar{\alpha})$ consisting in $\bar{\alpha} \times 100$\% of portfolio $x^{Sharpe(\overline{esg})}$ 
and  in

$(1 - \bar{\alpha}) \times 100$\% of  the risk-free asset $x^f$ , where 
\begin{equation}
	\label{alpha}
	\bar{\alpha} := (\bar{r}- r^f)/(r(x^{Sharpe(\overline{esg})}) - r^f)  \, .
\end{equation}

Calculate 

$std(x(\bar{\alpha})) = \bar{\alpha} std(x^{Sharpe(\overline{esg})}) +(1-\bar{\alpha}){std}^f$ ,

$esg(x(\bar{\alpha})) = \bar \alpha \, esg(x^{Sharpe(\overline{esg})}) + (1 - \bar \alpha) \, esg^f$.

Solve the problem 

\begin{equation}
	\label{min_var_for_given_r_and_esg}
	\begin{array}{l}
		\min_{x} \, (std(x))^2 -\rho(r(x) + esg(x)) \\  \\
		\mbox{s.t. $x \in$ } \left\{ x \ \left| \
		\begin{array}{l}
			x \in \bar{X}_0 \  \\
			r(x) \geq \bar{r} \\
			esg(x)  \geq  \bar \alpha \, esg(x^{Sharpe(\overline{esg})}) + (1 - \bar \alpha) \, esg^f 
			\\
		\end{array}
		\right. \right\} ,
	\end{array}
\end{equation}

and denote the solution $\bar{x}(\bar{\alpha})$.

If $ std(\bar{x}(\bar{\alpha})) > std(x(\bar{\alpha}))$, $x^{invest} := x(\bar{\alpha})$, otherwise $x^{invest} := \bar{x}(\bar{\alpha})$.

\vspace{0.3cm}
{\bf Case B}. $\bar{r} > r(x^{Sharpe(\overline{esg})})$.

Solve the problem
\begin{equation}
	\label{min_var_for_given_r_and_s}
	\begin{array}{r}
		\min_{x} \, (std(x))^2 -\rho(r(x) + esg(x)) \\ \\ 
		\mbox{s.t. $x \in$ } \left\{ x \ \left| \
		\begin{array}{l}
			x \in \bar{X}_0  \\
			r(x) \ge \bar{r} \\
			esg(x)  \geq esg(x^{Sharpe(\overline{esg})}) \\
		\end{array}
		\right. \right\} ,
	\end{array}
\end{equation}

the solution of this problem becomes $x^{invest}$.

\noindent
\textbf{END}

\textcolor{black}{Steps 1--5 of the scheme are straightforward, but Step 6 calls for some explanation.}  

\vspace{0.5cm}
\noindent
\underline{Validation of the TRIPLE AIMS scheme -- Step 6}

The first part of Step 6 (Case A) builds a portfolio composed of an $\alpha$ fraction of the Sharpe($\overline{esg}$) portfolio  $x^{Sharpe(\overline{esg})}$ and a $(1 - \alpha)$ fraction of the risk-free asset, with its MR, STDEV, and ESG on the line segment.
\[
\left(
\begin{array}{c}
	std(\alpha x^{Sharpe(\overline{esg})}) \\ 
	r(\alpha x^{Sharpe(\overline{esg})}) \\
	esg(\alpha x^{Sharpe(\overline{esg})})
\end{array} \right)
+ (1 - \alpha) \left(
\begin{array}{c}
	{std}^f \\ 
	r^f \\ 
	esg^f 
\end{array} \right)
, \ 0 \leq \alpha \leq 1 .
\]
or equivalently,
\[
\alpha \left(
\begin{array}{c}
	std(x^{Sharpe(\overline{esg})}) \\ 
	r(x^{Sharpe(\overline{esg})}) \\
	esg(x^{Sharpe(\overline{esg})})
\end{array} \right)
+ (1 - \alpha) \left(
\begin{array}{c}
	{std}^f \\ 
	r^f \\ 
	esg^f 
\end{array} \right)
, \ 0 \leq \alpha \leq 1 .
\]

Indeed, 

$\sqrt{(\alpha x^{Sharpe(\overline{esg})})^\top Q  (\alpha x^{Sharpe(\overline{esg})})} = \sqrt{\alpha^2}std(x^{Sharpe(\overline{esg})})    = \alpha \, std(x^{Sharpe(\overline{esg})})$. 

Likewise, 

$r(\alpha x^{Sharpe(\overline{esg})})  = \alpha r(x^{Sharpe(\overline{esg})})$ ,

$esg(\alpha x^{Sharpe(\overline{esg})}) = \alpha  esg(x^{Sharpe(\overline{esg})})$.

\begin{figure}
	\centering
	\begin{subfigure}{0.5\textwidth}
		\centering
		\includegraphics[width=1.0\linewidth]{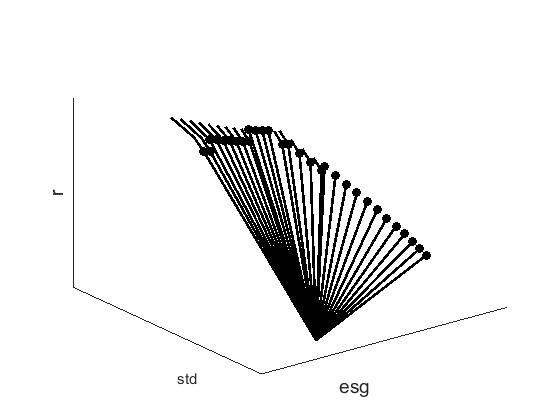}
		\caption{Low $esg^f$.}
		\label{fig:sub1}
	\end{subfigure}%
	\begin{subfigure}{0.5\textwidth}
		\centering
		\includegraphics[width=1.0\linewidth]{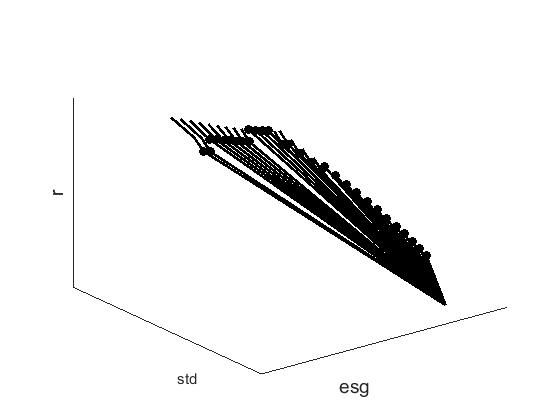}
		\caption{High $esg^f$.}
		\label{fig:sub2}
	\end{subfigure}
	\caption{The efficient frontier defined by values of $esg(x^{Sharpe(\overline{esg})})$ for  two values of $esg^f$,
		Sharpe$({\overline{esg})}$ points
		are represented by bullets; here $\bar{X}_0 = X_0$.}
	\label{Figure2}
\end{figure}

Observe that $\bar{\alpha}$ is uniquely defined by $\bar{r}$ and is independent of $esg^f$ (formula (\ref{alpha})). So given $\bar{r}$, the composition of the sought portfolio is always the same, irrespective of the value of $esg^f$.

\begin{Remark}
	The extent to which portfolio STDEV can be reduced below the STDEV of the Sharpe portfolio, with the help of the risk-free asset, depends only on the investor's propensity to sacrifice on the MR of the Sharpe portfolio. Whether such a sacrifice decreases or reduces the resulting ESG depends on the relation between $esg^f$ and the selected $\overline{esg}$.
\end{Remark} 

We assume that ESG indices for risk-free assets and ESG indices for risky assets are expressed on the same scale, e.g., $[1, 100]$ \textcolor{black}{(cf., e.g., \cite{SPGlobal2025})}. However, as mentioned before,  ESG indices for risk-free assets are incomparable with ESG indices for risky assets; hence, they cannot be simply summed up into one ESG measure. But in that case, the resulting portfolio can be assessed by a twin measure composed of a $\bar{\alpha}$ fraction of a risky asset-relevant ESG index and a $1 - \bar{\alpha}$ fraction of a country-relevant ESG index. Given $\bar{\alpha}$ being the share of portfolio Sharpe$({\overline{esg})}$ in an investing portfolio, we shall call such a pair the \emph{Twin $\bar{\alpha}$-ESG Index}.

The problem (\ref{min_var_for_given_r_and_esg}) is solved to check whether for given $\bar{r}$ and $esg(x(\bar{\alpha})) $ there exists an efficient portfolio $\bar{x}(\bar{\alpha})$ composed of all risky assets with STDEV lower than STDEV of portfolio $x(\bar{\alpha})$, for an example of such a phenomenon see Section \ref{experiments}. This cannot happen unless 
$esg(x(\bar{\alpha})) = esg(x^{Sharpe(\overline{esg})})$.

In the second part of this step (Case B), the sought efficient investing portfolio, satisfying constraints $r(x) \ge \bar{r}$ and $esg(x) \ge esg(x^{Sharpe(\overline{esg})})$, is found in the efficient set.

\section{Deriving of the Sharpe($\overline{esg}$) portfolio $x^{Sharpe(\overline{esg})}$}
\label{sharpe_s_der}

A portfolio $x^*$ that has the highest ratio $(r(x) - r^f) / std(x) $ and satisfies $esg(x) \geq \overline{esg}$ is derived by solving the following fractional programming optimization problem.
\begin{equation}
	\label{3D_Sharpe}
	\begin{array}{r}
		\max_{x}\, f(x) := (r(x) - r^f) / std(x) \\  \\
		\bar{X}^{\overline{esg}}_0 := \left\{ x \ \left| \
		\begin{array}{l}
			
			x \in \bar{X}_0  \\
			esg(x) \geq \overline{esg}  \\ 
		\end{array}
		\right. \right\}.
	\end{array}
\end{equation}

To solve problem \ref{3D_Sharpe} by a quadratic solver, we use the following transformation  (\cite{Cornuejols2006}, \cite{Cornuejols2018}).

\begin{Lemma}
	\label{frac}	
	Assuming that there exists a portfolio $x \in \bar{X}^{\overline{esg}}_0$ such that $\mu^\top x > r^f$, the portfolio $x^*$ with the maximum
	Sharpe ratio in $\bar{X}^{\overline{esg}}_0$ can be found by solving the following problem
	\begin{equation}
		\label{3D_Sharpe_trans}
		\begin{array}{rl}
			& \min_t \ t^\top Q t \\ \\
			\mbox{ s.t. } & \ (t; \kappa) \in  \tilde{X}^{\overline{esg}}_0, \\ \\
			& (\mu - r^f \unitv)^\top t = 1, 
		\end{array}
	\end{equation}
	where
	\[
	\tilde{X}^{\overline{esg}}_0 := \{ t \in \mathbf{R}^n, \ \kappa \in \mathbf{R} \ | \ \kappa > 0, \ \frac{t}{\kappa} \in \bar{X}^{\overline{esg}}_0 \ \} \ \bigcup \ (\mathbf{0}, 0),
	\]
	\textcolor{black}{where $\mathbf{0}$ is $n$ dimensional vector of zeros.}
	If $(t, \kappa)$ solves (\ref{3D_Sharpe_trans}), then $x^* = t/\kappa$.
\end{Lemma}

\begin{Remark}
	\label{transformation}
	The proof of equivalence of (\ref{3D_Sharpe}) and (\ref{3D_Sharpe_trans}), as in \cite{Cornuejols2006}, \cite{Cornuejols2018}, \textcolor{black}{extends the standard technique to show the equivalence between the optimization problem with fractional linear terms and linear constraints and its linear optimization counterpart.} It was originally given for the case $\bar{X}_0 = X_0$\,, i.e., when binary variables are absent. In other words, the proof was given for the case $\bar{X}^{\overline{esg}}_0 = X_0$. However, it also holds whenever binary variables are present, simply because in either case $\bar{X}^{\overline{esg}}_0 \subseteq X_0$ and both sets are compact (i.e., closed and bounded), and the binary variables $y_i$ are not present in the objective function that is transformed in problem (\ref{3D_Sharpe}), but only in the definition of the feasible set.
	
\end{Remark}

With $x = \frac{t}{\kappa}\,$, we have 
\begin{equation}
	\label{eqA2.2}
	\begin{array}{c}
		\min_t \ t^\top Q t \\ \\
		(t,\kappa) \in \left\{ 
		\begin{array}{c}
			\unitv\,t = \kappa \\ \\
			\kappa \geq 0 \\ \\
			l_i\,\kappa\,y_i \leq t_i \leq u_i\,\kappa \, y_i, \ y_i =  \{0, 1 \}, \ i = 1,\dots,n \\ \\ 
			\unitv\,y \leq k \\ \\
			esg(t) \geq \kappa\,\overline{esg} 
		\end{array}
		\right\} 
	\end{array}
\end{equation}

Problem (\ref{eqA2.2}) is a quadratic program with quadratic constraints and binary variables; it can be solved by a quadratic programming solver supporting binary variables.

Because of binary variables, set $\bar{X}^{\overline{esg}}_0$ is not convex. This fact has an important consequence, namely, neither the uniqueness of the Sharpe portfolio $x^{Sharpe(\overline{esg})}$ nor the efficiency of $x^*$ is guaranteed. However, both uniqueness and efficiency are guaranteed, as shown in Appendix \ref{appendix_B}, when 
\[
\begin{array}{r}
	\bar{X}^{\overline{esg}}_0 := \left\{ x \ \left| \
	\begin{array}{l}
		x \in X_0  \\
		esg(x) \geq \overline{esg}  \\ 
	\end{array}
	\right. \right\}
\end{array}
\]
i.e., when ${\bar{X}^{\overline{esg}}_0}$ is convex.

The issue of non-uniqueness of $x^{*}$ can be addressed as follows.
A portfolio $x^{**}$ that has the same ratio $(r(x) - r^f) / std(x) $ as the porfolio $x^*$ (i.e., the solution to problem (\ref{3D_Sharpe}) that has the highest  ratio $(r(x) - r^f) / std(x) $ in $\bar{X}^{\overline{esg}}_0$), the highest $r(x)$, and satisfies $esg(x) \geq \overline{esg}$, is a solution to the following optimization problem.
\begin{equation}
	\label{r_auxiliary}
	\begin{array}{ll}
		& \max_x r(x) \\ \\
		\mbox{s.t. } & x \in \left\{ x \ \left| \
		\begin{array}{l}
			x \in \bar{X}^{\overline{esg}}_0  \\
			r(x) = \lambda r(x^*) + (1 - \lambda) r^f \\
			std(x) = \lambda std(x^*) \\
			\lambda \geq 0
		\end{array}
		\right. \right\}
	\end{array}	
\end{equation}

\begin{Remark}
	\label{rem.max.r}
	Searching for a portfolio that has the highest ratio $(r(x) - r^f) / std(x) $ in $\bar{X}^{\overline{esg}}_0$, the highest $r(x)$, and satisfies $esg(x) \geq \overline{esg}$, gives the investor the largest range of effective investments that compromise between the  Sharpe($\overline{esg}$) portfolio $x^{Sharpe(\overline{esg})}$ and the risk-free asset (cf. Figure \ref{D2_multi_Sharpe}).
\end{Remark}

The issue of inefficiency of  $x^{**}$ can be addressed as follows.
A portfolio $x^{***}$ that has the same ratio $(r(x) - r^f) / std(x) $ and the same $r(x)$ as the portfolio $x^{**}$ (and the portfolio $x^*$) is a solution to the following optimization problem.
\begin{equation}
	\label{esg_auxiliary}
	\begin{array}{ll}
		& \max_x esg(x) \\ \\
		\mbox{s.t. } & x \in \left\{ x \ \left| \
		\begin{array}{l}
			x \in \bar{X}^{\overline{esg}}_0  \\
			r(x) = r(x^{**})  \\
			std(x) = std(x^{**}) \\
		\end{array}
		\right. \right\}
	\end{array}	
\end{equation}
The portfolio $x^{***}$ is the sought Sharpe$(\overline{esg})$ portfolio $x^{Sharpe(\overline{esg})}$, cf. Theorem~\ref{theorem4.1}. 

\begin{Theorem}
	\label{theorem4.1}
	Portfolio $x^{***}$ that solves problem (\ref{esg_auxiliary}) is a Sharpe$(\overline{esg})$ portfolio $x^{Sharpe(\overline{esg})}$.
\end{Theorem}

\noindent
{\bf Proof.}
First, observe that portfolio  $x^{***}$ that solves problem (\ref{esg_auxiliary})  satisfies 
\begin{equation}
	\label{eq_lem4.2}
	r(x^{***}) = r(x^{**}), std(x^{***}) = std(x^{**}), esg(x^{***}) \geq  \overline{esg} .
\end{equation}

Suppose there exists a portfolio $x$ feasible to problem (\ref{esg_auxiliary})  that dominates portfolio $x^{***}$, i.e., 
\[
r(x) = r(x^{***}), std(x) = std(x^{***}), esg(x) > esg(x^{***}) .
\]
But this contradicts that portfolio $x^{***}$ is the  solution to problem (\ref{esg_auxiliary}).

Portfolio $x^{***}$ has the highest  ratio $(r(x) - r^f) / std(x) $ in $\bar{X}^{\overline{esg}}_0$ with the highest $r(x) = r(x^{***})$ (thus, the smallest $std(x) = std(x^{***}))$, and for that $r(x)$ the highest $esg(x)$. By this, portfolio $x^{***}$ is efficient in $\bar{X}^{\overline{esg}}_0$. It is also efficient in $\bar{X}_0$ since all portfolios in $\bar{X}_0 \setminus \bar{X}^{\overline{esg}}_0$ have values $esg(x) < \overline{esg}$. 
Hence, portfolio $x^{***}$ is the Sharpe$(\overline{esg})$ portfolio $x^{Sharpe(\overline{esg})}$.
\mybox 

\begin{Remark}
	\label{remark4.1}
	Observe that in (\ref{r_auxiliary}) the condition $std(x) =  \lambda std(x^*)$ can be replaced by $std(x) \leq \lambda std(x^*)$. Indeed, in $\bar{X}^{\overline{esg}}_0$, there is no $x$ such that $ r(x) = \lambda r(x^*) + (1 - \lambda) r^f$ and $std(x) <  \lambda std(x^*) $ because this would contradict that the ratio $\frac{r(x^*) - r^f}{std(x^*)}$ has the highest value in $\bar{X}^{\overline{esg}}_0$.
	
	For the same reason, in (\ref{esg_auxiliary})
	the condition $std(x) = std(x^{**}) $ can be replaced by $std(x) \leq std(x^{**}) $.
	
	As discussed in Section \ref{experiments} (c.f. Appendix \ref{appendix_gurobi}), this is an important observation for the numerical tractability of (\ref{r_auxiliary}) and (\ref{esg_auxiliary}).

\end{Remark}

\begin{figure}
	\centering
	\includegraphics[scale=0.7]{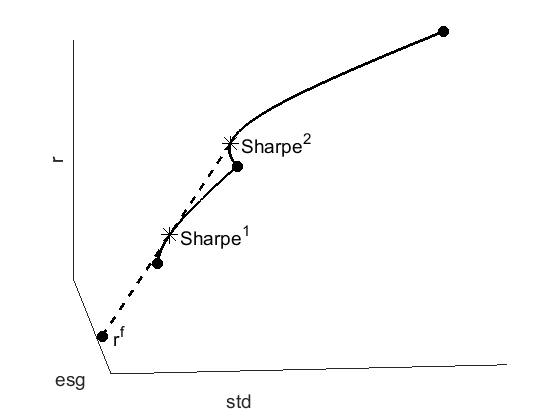}
	\caption{An illustration of the non-uniqueness of the Sharpe$({\overline{esg})}$ portfolio caused by the cardinality constraint $k \leq 2$ in a three-asset example problem.}
	\label{D3_multi_Sharpe}
\end{figure}

\begin{figure}
	\centering
	\includegraphics[scale=0.7]{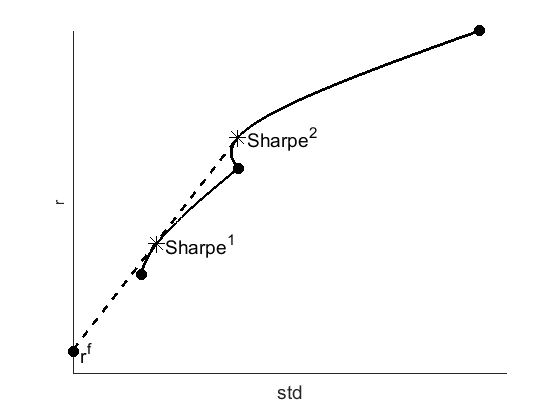}
	\caption{An illustration of the non-uniqueness of the Sharpe$({\overline{esg})}$ portfolio caused by the portfolio cardinality constraint $k \leq 2$ in a three-asset example problem -- a projection of the graph from Figure \ref{D3_multi_Sharpe} onto the ESG $ = 0$ plane.}
	\label{D2_multi_Sharpe}
\end{figure}

\section{An illustrative example}
\label{experiments}

\textcolor{black}{It needs to be stressed that the purpose of this article is by no means to investigate the realities of various financial markets where ESG-related investments are made. The sole purpose of the numerical example given in this section is to illustrate how the TRIPLE AIMS scheme works.}

First we describe the hardware and software environment, our data set, and the experimental setting.

\subsection{Solver used}
\label{experiments_solver}
To solve optimization problems in the TRIPLE AIMS scheme, we use Gurobi (version 10.0.0) for Microsoft Windows (x64) (\cite{GUROBI}).
It is a powerful general-purpose solver that can solve various kinds of mathematical programming problems with continuous and integer variables. It can be applied to, e.g., Mixed-Integer Linear Programming (MILP), Mixed-Integer Quadratic Programming (MIQP), and Mixed-Integer Quadratically Constrained Programming (MIQCP). It is a commercial product but licensed free for any academic user, with all functionalities available under paid licenses. The solver is installed on the 'Intel Core i7-7700HQ'-based laptop with 16 GB RAM. Except for $\text{NumericFocus}=3$, all other Gurobi settings are default.

In Appendix \ref{appendix_gurobi}, we show how to transform some of the optimization problems of the TRIPLE AIMS scheme so that Gurobi can find their global solutions.

\subsection{Data set and experimental setting}
\label{experiments_setting}
From the well-known OR-Library, we select the largest mean--variance data set 'Nikkei 225' \cite{Chang2000} with $n=225$ assets to make it our test data. \footnote{https://people.brunel.ac.uk/\textasciitilde mastjjb/jeb/info.html} \footnote{https://people.brunel.ac.uk/\textasciitilde mastjjb/jeb/orlib/files/port5.txt}
Data for $\nu$, a vector of ESG index values, are absent in 'Nikkei 225'.
Hence, we set $\nu$ as a vector of $n$ random numbers within the range from 0.1 to 100 with a uniform probability distribution \footnote{https://www.ibspan.waw.pl/\textasciitilde jmirofor/data.htm}.

Weekly price data for the Nikkei 225 (Japan) stocks from March 1992 to September 1997 form the basis of the selected mean–variance data set. Accordingly, we set $r^f=0.0000959$, i.e., $0.00959\%$, calculated on 'Basic Discount Rate and Basic Loan Rate' (in 1997, it was indicated as 'Official Discount Rate'), $0.5\%$, of the Bank of Japan as of October 1, 1997.
We arbitrarily set: $esg^f = 50$, $l_i = 0, u_i = 1, i = 1,\ldots,n$.

To set a reasonable value of the upper bound on the number of assets in portfolio, $k$, first we find portfolio $x^{\text{min}}$ that minimizes $std(\cdot)$ in $X_0$, i.e., $x^{\text{min}} = \arg\min_{x \in X_0} (std(x))^2$. This means that $x^{\text{min}}$ is
a solution to MR--STDEV--ESG without the portfolio cardinality constraint as well as the constraints on asset shares. Minimal variance solutions to such problems involve the highest number of assets with many of them having very low shares. Indeed, for 'Nikkei 225' and the cut-off threshold equal to 0.001, only 11 components of $x^{\text{min}}$ have values $\ge 0.001$. Since when rounding off all asset shares below that threshold to zero, the uninvested capital is merely 0.0004, we set $k=11$ as a rational upper bound on the number of portfolio assets.

We arbitrarily set the value of the (technical) regularization coefficient $\rho$ to $1 \times 10^{-8}$.

\subsection{Experiment results}
\label{experiments_results}
Below, in Tables \ref{tabela_case_A} and \ref{tabela_case_B}, we illustrate the operation of the TRIPLE AIMS scheme with five arbitrary selected pairs $(\overline{esg}, \bar{r})$. These pairs cover all possible scenarios, i.e., the so-called execution paths of the TRIPLE AIMS scheme. Table \ref{tabela_case_A} shows results for pairs $(\overline{esg}, \bar{r})$ which lead to 'Case A' of the TRIPLE AIMS scheme, and Table \ref{tabela_case_B} -- for pairs which lead to 'Case B'.
In Table \ref{tabela_case_A}, $std\, \text{DIFF} = std(\bar x(\bar\alpha)) - std(x(\bar\alpha))$. The '-' sign means that for a given pair $(\overline{esg}, \bar{r})$, the value in the table cell is not specified. Numbers, being a result of calculations, are rounded to the fourth decimal place.

For the five pairs $(\overline{esg}, \bar{r})$ considered, Gurobi solved each of the optimization problems resulting from the TRIPLE AIMS scheme in less than one second.

\begin{table}[ht]
	\centering
	\caption{The TRIPLE AIMS scheme -- Case A}
	\label{tabela_case_A}
	\renewcommand{\arraystretch}{1.5}
	\resizebox{\textwidth}{!}{
		\begin{tabular}{ccccccccccccccccc}
			\toprule
			$\overline{esg}$ & $\bar r$ &
			\multicolumn{3}{c}{\textbf{$x^{Sharpe(\overline{esg})}$}} &
			$r^{\text{max}}(\overline{esg})$ & $\bar\alpha$ & $1-\bar\alpha$ &
			$std(x(\bar\alpha))$ & $std(\bar x(\bar\alpha))$  & $std\, \text{DIFF}$ &
			\multicolumn{3}{c}{\textbf{$x^{invest}$}} &
			\multicolumn{2}{c}{\textbf{Twin $\bar{\alpha}$-ESG Index}}  \\
			\cmidrule(lr){3-5} \cmidrule(lr){12-14} \cmidrule(lr){15-16}
			& & $std$ & $r$ & $esg$ & & & & & & & $std$ & $r$ & $esg$ & Country & Asset \\
			\midrule
			30&0.0015&0.0251&0.0035&52.5707&0.0037&0.4136&0.5864&0.0104&0.0188&0.0084&0.0104&0.0015&-&29.3179&21.7454\\
			80&0.0015&0.0253&0.0033&80.0899&0.0034&0.4393&0.5607&0.0111&0.0188&0.0077&0.0111&0.0015&-&28.0339&35.1853\\
			95&0.0020&0.0258&0.0024&95.0000&0.0024&0.8385&0.1615&0.0216&0.0209&-0.0008&0.0209&0.0020&87.7314&-&-\\
			\bottomrule
		\end{tabular}
	}
\end{table}

\begin{table}[ht]
	\centering
	\caption{The TRIPLE AIMS scheme -- Case B}
	\label{tabela_case_B}
	\renewcommand{\arraystretch}{1.5}
	\resizebox{\textwidth}{!}{
		\begin{tabular}{ccccccccc}
			\toprule
			$\overline{esg}$ & $\bar r$ &
			\multicolumn{3}{c}{\textbf{$x^{Sharpe(\overline{esg})}$}} &
			$r^{\text{max}}(\overline{esg})$ &
			\multicolumn{3}{c}{\textbf{$x^{invest}$}}  \\
			\cmidrule(lr){3-5} \cmidrule(lr){7-9} 
			& & $std$ & $r$ & $esg$ & & $std$ & $r$ & $esg$ \\
			\midrule
			30&0.0036&0.0251&0.0035&52.5707&0.0037&0.0267&0.0036&52.5707\\
			80&0.0034&0.0253&0.0033&80.0899&0.0034&0.0268&0.0034&80.0899\\
			\bottomrule
		\end{tabular}
		}
\end{table}

\subsection{Discussion}
\label{discussion}
For two pairs $(\overline{esg}, \bar{r})$ (the first two rows of Table \ref{tabela_case_A}), including the risk-free asset is beneficial for investors in terms of lowering STDEV, i.e., $std\, \text{DIFF}>0$, and $x(\bar \alpha)$ is the sought portfolio $x^{invest}$.

For pair $(\overline{esg}, \bar{r}) = (95, 0.0020)$ (the last row of Table \ref{tabela_case_A}) and for the corresponding $esg(x(\bar{\alpha}))$, there exists an efficient portfolio $\bar{x}(\bar{\alpha})$  composed of all risky assets with STDEV lower than STDEV of portfolio $x(\bar{\alpha})$, i.e., $std\, \text{DIFF}<0$. This means that, in this case, including the risk-free asset is not beneficial for investors in terms of STDEV, and the TRIPLE AIMS scheme offers them portfolio $\bar{x}(\bar{\alpha})$, an efficient solution to MR--STDEV--ESG problem (\ref{3D_discr}), as the sought portfolio $x^{invest}$.
This situation never occurs for the bi-objective MR--STDEV problem, where a portfolio that is a convex combination of the risk-free asset and the Sharpe portfolio always has STDEV lower than a portfolio with the same return but composed of risky assets only (see Figure \ref{Figure1}).

Table \ref{tabela_case_B} corresponds to scenarios where the targeted value of the portfolio mean return, $\bar r$, is greater than the mean return of the Sharpe$({\overline{esg}})$ portfolio; in such cases, investors are provided with an efficient portfolio of the MR--STDEV--ESG problem (\ref{3D_discr}). This is a situation analogous to the bi-objective MR--STDEV.

By changing values of parameters $\overline{esg}$ and $\bar{r}$, investors can use the TRIPLE AIMS scheme to find their most preferred portfolio $x^{invest}$. As investors select the targeted value of the portfolio ESG index and then specify the targeted value of the portfolio mean return, expressing their preferences is a two-stage process. By specifying a desired value of the mean return, investors indirectly disclose their attitude to risk.

The negligible optimization times in our test problem in  all scenarios considered clearly indicate that investors can use the TRIPLE AIMS scheme, coupled to a contemporary optimization package, for problems of realistic sizes iteratively and interactively, until they feel that the resulting portfolio suits their preferences best.

\section{Strengths and limitations of the proposed approach}
\label{limitations}
In our approach to the tri-objective MR--STDEV--ESG investing problem, the risk-free asset is taken into account. By this, we allow the investor to select portfolios that are not available under the assumption that only all-risky assets exist. This is particularly important for investors who take ESG factors into account and for whom risk acceptance is very low. However, we have also identified cases where combining risky assets with the risk-free asset is not beneficial.

\textcolor{black}{The strength of our work, as we see it, is in providing complete technical guidance on how to proceed if one is faced with environmental, social, and governance aspects when investing, taking into account practical issues of portfolio composition, i,e,. the portfolio cardinality and the presence of thresholds for asset inclusion into portfolios. These aspects to be modeled require the use of discrete variables, which significantly complicates, theoretically and numerically, the nature of the basic MR--STDEV problem, but, as shown, can be mastered within the exact optimization paradigm.}

\textcolor{black}{This article presents the results of a methodological research. Investigations related to specific markets require access to real data that, if full-scale and recent, requires access to commercial databases. Because of this, we are compelled to experiment with realistic but only illustrative examples.}

The MR--STDEV--ESG problem (\ref{3D_discr}) is modeled with only two real-world constraints: lower and upper bounds on asset shares, and the upper bound on the number of assets in the portfolio. Although these are important constraints from an investment practice perspective, investors may need a richer set of practical constraints. As long as additional constraints remain linear, their inclusion into the TRIPLE AIMS scheme is straightforward.

\section{Concluding remarks}
\label{conclusions}
In this work, in analogy to the classic bi-objective Markowitz portfolio investing problem with the risk-free asset, we examine its extension to consider ESG indices, lower and upper bounds on asset shares in portfolios, and the portfolio cardinality constraint. We show that for such an extension, despite the resulting nonconvexity of sets of feasible portfolios, globally optimal portfolios can be ensured with exact optimization in existence.

Albeit the work is theoretical, we have demonstrated the effective operation of its main element, the TRIPLE AIMS scheme, on a medium-scale, realistic mean–variance data set taken from the literature.

\vspace{1cm}
\noindent
\textbf{Code and data}

All the data used in the numerical experiments are available through the links provided in Section \ref{experiments_setting}. In the experiments, a publicly available solver has been used (\cite{GUROBI}).

\section*{Appendix A}
\label{appendix_A}
Data for Figure \ref{Figure1} -- Figure \ref{Figure2}:  

the Markowitz \citep{Markowitz1952} three assets problem data 
\[
\begin{array}{cl}
	Q = & \left\| \begin{array}{ccc}
		0.011 &    0.012 &    0.013 \\
		0.012 &    0.058 &    0.055 \\
		0.013 &    0.055 & 0.094
	\end{array}    \right\|  \\ 
	\mu =  &
	\begin{array}{ccc}
		(0.089 & 0.214 &  0.235)  
	\end{array} \\ 
	r^f =  &
	\begin{array}{l}
		0.070  
	\end{array} \\ 
	\nu = & 
	\begin{array}{ccc}
		(0.350 & 0.214 & 0.089)     
	\end{array} \\ 
	esg^f = & 
	\begin{array}{l}
		0.089  \mbox{ -- Figure \ref{Figure2} (a)}        \end{array} \\ 
	esg^f = & 
	\begin{array}{l}
		0.300  \mbox{ -- Figure \ref{Figure2} (b)}        \end{array}
\end{array}    
\]

Data for Figure \ref{D3_multi_Sharpe} and Figure \ref{D2_multi_Sharpe}: 

\[
\begin{array}{cl}
	Q' =  &  0.1 \, Q  \\ 
	\mu = & 
	\begin{array}{ccc}
		(0.1089 & 0.140 & 0.18)
	\end{array} \\ 
	r^f = &
	\begin{array}{l}
		0.086
	\end{array} \\ 
	\nu =  &
	\begin{array}{ccc}
		(0.350 & 0.214 & 0.000)
	\end{array}
\end{array}
\]

\section*{Appendix B}
\label{appendix_B}

If binary variables are not present, i.e., if $\bar{X}_0 = X_0$ and
\[
\begin{array}{r}
	\bar{X}^{\overline{esg}}_0 := \left\{ x \ \left| \
	\begin{array}{l}
		x \in X_0  \\
		esg(x) \geq \overline{esg} \, , \\ 
	\end{array}
	\right. \right.
\end{array}
\]
set $\bar{X}^{\overline{esg}}_0$ is convex and, as shown below (Theorem \ref{3D_Sharpe_portfolio_efficient}), the Sharpe($\overline {esg})$ portfolio $x^{Sharpe(\overline{esg})}$ is unique and efficient. 

\begin{Lemma}
	\label{3D_Sharpe_portfolio_uniq}	
	The solution to problem (\ref{3D_Sharpe}) is unique.
\end{Lemma}

\noindent
{\bf Proof.}
Problem (\ref{3D_Sharpe}) is a linear-quadratic fractional programming problem with a polyhedral feasible set. With the use of the transformation proposed in Lemma \ref{frac}, problem (\ref{3D_Sharpe}) can be transformed to a quadratic programming problem (\ref{3D_Sharpe_trans}). Since matrix $Q$ is positive definite, $x^\top Qx$ is a strictly convex function, and the solution to (\ref{3D_Sharpe_trans}) is unique. Moreover, since there is a one-to-one correspondence between the solution to (\ref{3D_Sharpe_trans}) and solution to (\ref{3D_Sharpe}) (Lemma \ref{frac}), the solution to problem (\ref{3D_Sharpe}), is unique.
\mybox

\begin{Theorem}
	\label{3D_Sharpe_portfolio_efficient}
	Portfolio $x$ that is the solution to problem (\ref{3D_Sharpe}) is an efficient portfolio to problem MR--STDEV--ESG.
\end{Theorem}

\noindent
{\bf Proof.}
Let us assume that $x$ is not an efficient portfolio to problem MR--STDEV--ESG. This means that there is a portfolio $x', x' \neq x$, admissible to problem MR--STDEV--ESG, that dominates $x$. Then
\begin{equation}
	\label{domin_conv}
	r(x') \ge r(x), std(x') \le std(x), esg(x') \ge esg(x)\,,
\end{equation}
and at least one of these inequalities is strict.

As $esg(x') \ge esg(x) \ge \overline{esg}$, $x'$ is admissible to (\ref{3D_Sharpe}), neither of the first two inequalities (\ref{domin_conv}) can be strict, because that would imply that $f(x') > f(x)$, which contradicts that $x$ is a solution to problem (\ref{3D_Sharpe}).

Let us therefore consider the following case
\begin{equation*}
	r(x') = r(x), std(x') = std(x), esg(x') > esg(x) \,.
\end{equation*}
However, based on Lemma \ref{3D_Sharpe_portfolio_uniq}, the following implication holds
\begin{equation*}
	r(x') = r(x), std(x') = std(x) \rightarrow x' = x \,,
\end{equation*}
which contradicts the assumption $x' \neq x$.
\mybox

\section*{Appendix C}
\label{appendix_gurobi}
To derive the Sharpe(${\overline{esg}})$ portfolio $x^{Sharpe(\overline{esg})}$, a solver needs to solve the corresponding MIQCP problem (\ref{eqA2.2}) that involves bilinear ‘continuous $\times$  binary’ terms $\kappa y_i$. However, when solving such problems, Gurobi effectively handles constraints with the bilinear terms during the branch-and-cut phase (see \cite{GUROBI}).

In the case of problem (\ref{r_auxiliary}), according to Remark \ref{remark4.1}, constraint $std(x)=\lambda std(x^{*})$
is replaced by $std(x) \le \lambda std(x^{*})$ which is equivalent to
\begin{equation}
	\label{constr_var}
	x^\top Q x - C\lambda^2 \le 0\, ,
\end{equation}
where $C=(std(x^{*}))^2$.

Even if $Q$ is positive definite, the matrix of the quadratic form (of size $(n+1)\times(n+1)$) corresponding to the left-hand side of this constraint is not positive semidefinite, because it has $-C$ on the diagonal entry associated with variable $\lambda$. Gurobi will therefore treat this as a quadratic constraint that is nonconvex and will not accept the model in this raw quadratic form; forcing the solver to handle nonconvex problems does not guarantee a global optimum.

However one can factorize $Q$ (e.g., using the Cholesky method) to obtain $Q=R^\top R, \, R \in \mathbb{R}^{n\times n}$. Then, $x^\top Q x = x^\top (R^\top R)x = (Rx)^\top(Rx) = \|R x\|_2^2$, and constraint (\ref{constr_var}) becomes
$\|R x\|_2^2 \le C \lambda^2$ which is equivalent to
\begin{equation}
	\label{constr_norm_temp}
	\|R x\|_2 \le \sqrt{C} \lambda\,.
\end{equation}
By introducing $n$ auxiliary variables $w_i \in \mathbb{R}, i=1,\ldots,n$, and an auxiliary variable $t, t \ge 0$, together with additional $n$ linear constraints $w_i = (Rx)_i, i = 1,\ldots,n$, and constraint $t = \sqrt{C} \lambda$, we can rewrite (\ref{constr_norm_temp}) as
\begin{equation}
	\label{constr_norm_variables}
	\|w\|_2 \le t\,.
\end{equation}
that is a second-order cone constraint handled by Gurobi by the so-called norm constraint. Since Gurobi accepts them only with equalities, (\ref{constr_norm_variables}) needs to be replaced by $\|w\|_2 = u, \, u\ge 0 $, with additional constraint $u \le t$.

For problem (\ref{esg_auxiliary}) be tractable by Gurobi, its third constraint has to be replaced by an equivalent $(std(x))^2 \le (std(x^{**}))^2$ that defines a convex set (see also Remark \ref{remark4.1}).

\bibliographystyle{elsarticle-harv}
\bibliography{3D_portfolio.bib}

@misc{CSRD2022,
author = {{Directive, {EU}}},
title = {Directive {2022/2464 of the European Parliament and of the Council}},
year = {2022},
url = {https://eur-lex.europa.eu/eli/dir/2022/2464/oj/eng},
}

@Misc{Eco-fiendly2024,
	author = {Stein, Zach},
	howpublished = {Web portal}, 	month        = {July},
	title        = {Eco-Friendly Portfolio},
	year = {2024},
	note = {\url{https://	www.carboncollective.co/sustainable-investing/eco-friendly-portfolio} [Accessed: July 2024]},
}

@Incollection{Steuer2008,
	author="Steuer, Ralph E.
	and Qi, Yue
	and Hirschberger, Markus",
	editor = "Zopounidis, Constantin
	and Doumpos, Michael
	and Pardalos, Panos M.",
	title = "Portfolio Selection in the Presence of Multiple Criteria",
	bookTitle="Handbook of Financial Engineering",
	year = "2008",
	publisher="Springer US",
	address="Boston, MA",
	pages = "3--24",
	isbn="978-0-387-76682-9",
	doi="10.1007/978-0-387-76682-9_1",
	url="https://doi.org/10.1007/978-0-387-76682-9_1",
}

@Article{SteuerQiHirschberger2007,
		title={Suitable-portfolio investors, nondominated frontier sensitivity, and the effect of multiple objectives on standard portfolio selection},
	author={Ralph E. Steuer and Yue Qi and Markus Hirschberger},
	journal={Annals of Operations Research},
	year={2007},
	volume={152},
	pages={297--317},
	doi = {10.1007/s10479-006-0137-1},
}

@article{SteuerQiWimmer2024,
	title = {Computing cardinality constrained portfolio selection efficient frontiers via closest correlation matrices},
	journal = {European Journal of Operational Research},
	volume = {313},
	number = {2},
	pages = {628-636},
	year = {2024},
	issn = {0377-2217},
	doi = {https://doi.org/10.1016/j.ejor.2023.08.026},
	url = {https://www.sciencedirect.com/science/article/pii/S0377221723006550},
	author = {Ralph E. Steuer and Yue Qi and Maximilian Wimmer}
}

@Article{Juszczuk_all2023,
	author = {Juszczuk, Przemysław and Kaliszewski, Ignacy and Miroforidis, Janusz and Podkopaev Dmitry},
	journal = {International Transactions in Operational Research},
	year = {2023},
	volume = {30},
	pages = {2395--2414},
	title = {Mean return – standard deviation efficient frontier approximation
	with low-cardinality portfolios in the presence of the risk-free asset},
	doi = {10.1111/itor.13121},
}

@Article{Markowitz1952,
	author    = {Markowitz, Harry},
	title     = {Portfolio selection},
	journal   = {Journal of Finance},
	year      = {1952},
	volume    = {7},
	number    = {1},
	pages     = {77-91},
	doi       = {10.2307/2975974},
}

@Article{Steuer2016portfolio,
  author    = {Steuer, Ralph E. and Hirschberger, Markus and Deb, Kalyanmoy},
  title     = {Extracting from the relaxed for large-scale semi-continuous variable nondominated frontiers},
  journal   = {Journal of Global Optimization},
  year      = {2016},
  volume    = {64},
  number    = {1},
  pages     = {33--48},
  month     = {Jan},
  issn      = {1573-2916},
  comment   = {Przedstawiono na seminarium 2018-01-17 przez DP, odbior DP 2018-01},
  day       = {01},
  doi       = {10.1007/s10898-015-0305-4},
  tags      = {NCN, Markowitz},
}

@Book{Elton2014book,
  title     = {Modern portfolio theory and investment analysis},
  publisher = {John Wiley \& Sons},
  year      = {2014},
  author    = {Elton, {Edwin J} and Gruber, {Martin J} and Brown, {Stephen Jeffrey} and Goetzmann, {William N}},
  address   = {United States of America},
  edition   = {9th},
  isbn      = {9781118469941},
  language  = {English},
}

@Article{Utz2014,
  author   = {Sebastian Utz and Maximilian Wimmer and Markus Hirschberger and Ralph E. Steuer},
  title    = {Tri-criterion inverse portfolio optimization with application to socially responsible mutual funds},
  journal  = {European Journal of Operational Research},
  year     = {2014},
  volume   = {234},
  number   = {2},
  pages    = {491--498},
  issn     = {0377-2217},
  comment  = {60 years following Harry Markowitz's contribution to portfolio theory and operations research},
  doi      = {10.1016/j.ejor.2013.07.024},
  url      = {http://www.sciencedirect.com/science/article/pii/S037722171300605X},
}

@Article{Utz2015,
  author    = {Sebastian Utz and Maximilian Wimmer and Ralph E. Steuer},
  title     = {Tri-Criterion Modeling for Constructing More-Sustainable Mutual Funds},
  journal   = {European Journal of Operational Research},
  year      = {2015},
  volume    = {246},
  number    = {1},
  pages     = {331--338},
  month     = {October},
  publisher = {Elsevier},
  url       = {https://epub.uni-regensburg.de/31634/},
}

@Article{Tobin1958,
  author  = {Tobin, James},
  title   = {Liquidity Preference as Behavior Towards Risk},
  journal = {Review of Economic Studies},
  year    = {1958},
  volume  = {25},
  number  = {2},
  pages   = {65-86},
  url     = {https://EconPapers.repec.org/RePEc:oup:restud:v:25:y:1958:i:2:p:65-86.},
}

@Article{Chang2000,
  author   = {T.-J. Chang and N. Meade and J.E. Beasley and Y.M. Sharaiha},
  title    = {Heuristics for cardinality constrained portfolio optimisation},
  journal  = {Computers \& Operations Research},
  year     = {2000},
  volume   = {27},
  number   = {13},
  pages    = {1271--1302},
  issn     = {0305-0548},
  comment  = {source of Beasley data sets; Article "Szczur"},
  doi      = {10.1016/S0305-0548(99)00074-X},
  tags     = {Markowitz, aviation},
  url      = {http://www.sciencedirect.com/science/article/pii/S030505489900074X},
}

@Book{Jacob1984book,
  title     = {Investments},
  publisher = {Richard D. Irwin Inc.},
  year      = {1984},
  author    = {N.L. Jacob and R.R Pettit},
  address   = {Homewood, USA},
}

@Article{Elton2000,
  author    = {Edwin J. Elton and Martin J. Gruber},
  title     = {The Rationality of Asset Allocation Recommendations},
  journal   = {The Journal of Financial and Quantitative Analysis},
  year      = {2000},
  volume    = {35},
  number    = {1},
  pages     = {27--41},
  issn      = {00221090, 17566916},
  publisher = {Cambridge University Press},
  url       = {http://www.jstor.org/stable/2676237},
}

@Article{Artzner1999,
  author   = {Artzner, Philippe and Delbaen, Freddy and Eber, Jean-Marc and Heath, David},
  journal  = {Mathematical Finance},
  title    = {Coherent Measures of Risk},
  year     = {1999},
  number   = {3},
  pages    = {203-228},
  volume   = {9},
  doi      = {10.1111/1467-9965.00068},
  eprint   = {https://onlinelibrary.wiley.com/doi/pdf/10.1111/1467-9965.00068},
  url      = {https://onlinelibrary.wiley.com/doi/abs/10.1111/1467-9965.00068},
}

@Book{Cornuejols2006,
title     = {Optimization Methods in Finance},
publisher = {Carnegie Mellon University},
year      = {2006},
author    = {G. Cornu\'ejols and R. T{\"u}t{\"u}nc{\"u}},
address   = {Pennsylvania}
}

@Book{Cornuejols2018,
  title     = {Optimization Methods in Finance},
  publisher = {Cambridge University Press},
  year      = {2018},
  author    = {G. Cornu\'ejols and R. T{\"u}t{\"u}nc{\"u}},
  address   = {Cambridge, UK},
}

@misc{GUROBI, 
author = {GUROBI}, 
year = {2024}, 
title = {{GUROBI Optimizer}}, 
howpublished = {\url{https://www.gurobi.com/solutions/gurobi-optimizer/}}, 
note = {Last accessed September 31, 2024} 
}

@book{Miettinen_1999,
  author    = {Kaisa M. Miettinen},
  year      = {1999},
  title     = {{Nonlinear Multiobjective Optimization}},
  publisher = {Kluwer Academic Publishers}
}

@techreport{WhoCaresWin_2004,
  author = {{United Nations, The Global Compact}},
  title = {{Who Cares Wins: Connecting the Financial Markets to a Changing World}},
  year = {2004},
  institution = {The Global Compact},
  url = {https://www.unglobalcompact.org/docs/issues_doc/Financial_markets/who_cares_who_wins.pdf},
  note = {Accessed 6 May 2025}
}

@inbook{Kirchhoff2024,
	author="Kirchhoff, Klaus Rainer
	and Nief{\"u}nd, S{\"o}nke
	and von Pressentin, Julian",
	chapter = "The Origin Story of ESG",
	title="ESG: Sustainability as a Strategic Success Factor",
	year="2024",
	publisher="Springer Fachmedien Wiesbaden",
	address="Wiesbaden",
	pages="7--12",
	isbn="978-3-658-45831-7",
	doi="10.1007/978-3-658-45831-7_2",
	url="https://doi.org/10.1007/978-3-658-45831-7_2"
}

@Article{Cesarone_2022,
AUTHOR = {Cesarone, Francesco and Martino, Manuel Luis and Carleo, Alessandra},
TITLE = {Does ESG Impact Really Enhance Portfolio Profitability?},
JOURNAL = {Sustainability},
VOLUME = {14},
YEAR = {2022},
NUMBER = {4},
ARTICLE-NUMBER = {2050},
URL = {https://www.mdpi.com/2071-1050/14/4/2050},
ISSN = {2071-1050},
DOI = {10.3390/su14042050}
}

@article{Garcia-Bernabeu_2024,
title = {{ESG} integration in portfolio selection: {A} robust preference-based multicriteria approach},
journal = {Operations Research Perspectives},
volume = {12},
pages = {100305},
year = {2024},
issn = {2214-7160},
doi = {https://doi.org/10.1016/j.orp.2024.100305},
url = {https://www.sciencedirect.com/science/article/pii/S2214716024000095},
author = {Ana Garcia-Bernabeu and Adolfo Hilario-Caballero and Fabio Tardella and David Pla-Santamaria}
}

@article{Pedersen_2021,
title = {Responsible investing: {The ESG}-efficient frontier},
journal = {Journal of Financial Economics},
volume = {142},
number = {2},
pages = {572-597},
year = {2021},
issn = {0304-405X},
doi = {https://doi.org/10.1016/j.jfineco.2020.11.001},
url = {https://www.sciencedirect.com/science/article/pii/S0304405X20302853},
author = {Lasse Heje Pedersen and Shaun Fitzgibbons and Lukasz Pomorski}
}

@article{Mounir_2025,
title = {Curvature and the mean-variance-{ESG} frontier: {A} new measure of risk-return-{ESG} trade-offs},
journal = {Finance Research Letters},
volume = {74},
pages = {106765},
year = {2025},
issn = {1544-6123},
doi = {https://doi.org/10.1016/j.frl.2025.106765},
url = {https://www.sciencedirect.com/science/article/pii/S1544612325000303},
author = {Amine Mounir}
}

@article{Oliver_Yebenes2024,
  author    = {Mónica Oliver Yébenes},
  title     = {Climate change, {ESG} criteria and recent regulation: challenges and opportunities},
  journal   = {Eurasian Economic Review},
  year      = {2024},
  volume    = {14},
  number    = {1},
  pages     = {87--120},
  doi       = {10.1007/s40822-023-00251-x},
  url       = {https://doi.org/10.1007/s40822-023-00251-x},
  issn      = {2147-429X},
  date      = {2024-03-01}
}

@misc{SPGlobal2025,
  author    = {{S\&P Global}},
  title     = {{S\&P Global - Financial Intelligence and ESG Data Provider}},
  year      = {2025},
  url       = {https://www.spglobal.com},
  note      = {Accessed 6 May 2025}
}

@misc{RWI2023,
  author       = {{Risk Watch Initiative}},
  title        = {{ESG Index 2023}},
  year         = {2023},
  url 		   = {https://risk-indexes.com/esg-index/},
  note         = {Accessed: 2025-07-03}
}

@misc{ESG2024,
  author       = {{FTSE Russell}},
  title        = {{FTSE IX Global ESG Equal Weight Index – Index Methodology}},
  year         = {2024},
  url          = {https://www.lseg.com/en/ftse-russell/indices/esg-index#t-methodology},
  note         = {Accessed: 2025-07-03}
}

\end{document}